\documentclass[%
 reprint,
 amsmath,amssymb,
 aps,
 pra,
 longbibliography,
]{revtex4-2}

\usepackage{graphicx}% Include figure files
\usepackage{dcolumn}% Align table columns on decimal point
\usepackage{bm}
\usepackage[
    colorlinks=true,
    citecolor=green,      % <--- Change 'blue' to your preferred color (e.g., red, green, cyan)
    linkcolor=black,     % Colors page numbers/sections if needed
    urlcolor=black       % Colors URLs if needed
]{hyperref}
\usepackage{float}
\usepackage[T1]{fontenc}
\usepackage{lmodern}
\usepackage{amsmath}
\usepackage{amsmath,amssymb,amsthm,mathtools}
\usepackage{graphicx,booktabs,microtype}
\usepackage{xcolor}
\pdfmapfile{+cm.map}
\pdfmapfile{+cmextra.map}
\pdfmapfile{+symbols.map}

\usepackage{amsmath,amssymb}
\usepackage{tikz}
\usetikzlibrary{arrows.meta}
\pdfmapfile{+rsfs.map}
\usepackage{amsmath,amssymb,amsthm,mathtools,mathrsfs}
\usepackage{booktabs,graphicx}
\usepackage[top=23mm,bottom=24mm,left=26mm,right=26mm]{geometry}
\newtheorem{theorem}{Theorem}

\newcommand{\Tr}{\operatorname{Tr}}
\newcommand{\id}{\operatorname{id}}
\newcommand{\cF}{\mathcal F}
\newcommand{\cE}{\mathcal E}

\newcommand{\cD}{\mathcal D}

\newcommand{\ketbra}[1]{|#1\rangle\!\langle #1|}
\newcommand{\Dpriv}{\Delta_{\mathrm{priv}}}
\newcommand{\spec}{\operatorname{spec}}
\begin{document}

\title{Private-Capacity Superactivation with Fully Separable Discordant Inputs}

\author{Fadwa El Ayachi}
\email{fadwa.elayachi-ext@um6p.ma}
\author{Zouheir Rezki}
\email{zouheir.rezki@um6p.ma}
\affiliation{College of Computing, University Mohammed VI Polytechnic, Morocco }

\date{\today}% It is always \today, today,
             %  but any date may be explicitly specified

\begin{abstract}
Can two quantum channels of zero private classical capacity
jointly transmit a secret message when the sender prepares
every qubit locally? We construct an equiprobable binary
encoding for a correlated two-qubit Pauli channel paired with
a four-dimensional erasure channel. For every erasure
probability \(1/2\leq p<1\), the pair achieves a positive
asymptotic private rate with fully separable codewords at
every blocklength. A Bell measurement on the surviving
fully separable output reveals an outcome that rules out
one letter. In the weak-signal limit, receiver information
grows linearly with the encoding contrast, while leakage
to the full environment grows quadratically. For a class
of channel pairs including this construction, we bound the
one-use private-information advantage by the helper survival
probability times the one-sided discord of the complete,
message-labelled encoding. At half erasure, the direct
rate peaks at an intermediate discord and vanishes when
the two letters coincide.
\end{abstract}

\maketitle

\section*{Introduction}

The private classical capacity $P(\mathcal{N})$ is the rate
at which a quantum channel can transmit classical messages
reliably to Bob and secretly from its environment
~\cite{Devetak2005,Cai2004}.
Smith and Yard established superactivation for quantum
capacity~\cite{SmithYard2008}, later extended to Gaussian
channels~\cite{SmithSmolinYard2011}.
Li \textit{et al.} and Smith and Smolin demonstrated
nonadditivity of private capacity
~\cite{Li2009,SmithSmolin2009Privacy}.
Two channels can each have zero private capacity and acquire
positive private capacity when used together
~\cite{ZhuWang2026,HalderElkouss2026}.
Does this effect require Alice to entangle the systems she sends?
Although entanglement is a fundamental resource in quantum
communication, its generation and preservation remain
challenging in noisy environments, where it can disappear
within a finite time~\cite{YuEberly2009}.
Quantum discord, however, captures nonclassical correlations
that can exist in fully separable states
~\cite{OllivierZurek2001,HendersonVedral2001,Modi2012,Piani2008}.
Its resilience against particular decoherence processes
~\cite{Werlang2009,Mazzola2010,Auccaise2011} and its operational
significance in quantum information processing
~\cite{Gu2012,Cavalcanti2011,MadhokDatta2011}
motivate investigating its role in private-capacity
superactivation.  

Zhu and Wang identified a mechanism for private-capacity
superactivation in which a weak signal opens an otherwise
impossible receiver outcome, while environmental leakage
grows only quadratically~\cite{ZhuWang2026}.
Uthirakalyani G, Halder, and Elkouss obtained activation at
half erasure using a six-Pauli channel, a qubit helper, and
an equiprobable binary code~\cite{HalderElkouss2026}.
Hirche extended activation of the same Pauli channel with a
qubit helper throughout $1/2\leq p<1$, deriving a lower bound
proportional to $(1-p)^2/p$~\cite{Hirche2026}.
However, every convex mixture of the two explicit encoding
states of Ref.~\cite{HalderElkouss2026} remains entangled
across the main-input--helper partition (Appendix A).

Here, we demonstrate private-capacity superactivation with
fully separable inputs by pairing a correlated two-qubit
Pauli channel with a four-dimensional erasure channel.
We derive a strictly positive analytical lower bound on
the joint private capacity for every erasure probability
$1/2\leq p<1$, preserving full separability across all
transmitted qubits at every blocklength.
The activation mechanism arises from a spectral asymmetry
that yields linear information gain at Bob and quadratic
leakage to Eve.

Furthermore, we derive an analytical upper bound on the
one-use private information advantage in terms of the
one-sided discord of the complete, message-labelled encoding.
We evaluate this discord exactly and characterize its
interplay with the encoding contrast and erasure probability.
Our results broaden the characterization of the
necessary quantum correlations in input preparation
beyond entanglement. While entanglement constitutes
a particular form of quantum correlations, we
demonstrate that it is not necessary for
private-capacity superactivation. Instead, more
general nonclassical correlations, quantified by
the one-sided discord of the complete encoding,
constitute a necessary, but not sufficient,
condition for a positive one-use private-information
advantage within the considered channel class.

 Section~\ref{sec:channels} specifies the preparations and channels. Section~\ref{sec:rate} proves superactivation. Section~\ref{sec:discord} relates the one-use private advantage to the discord of the complete encoding.

\section{Fully separable encoding and channels}\label{sec:channels}
\subsection{Encoding the binary message}
\begin{figure*}[t]
 \centering
 \begin{tikzpicture}[
   >={Latex[length=2.0mm]},
   every node/.style={font=\small},
   block/.style={draw,rounded corners=2pt,align=center,
                 minimum width=28mm,minimum height=11mm},
   terminal/.style={draw,rounded corners=1pt,align=center,
                    minimum width=23mm,minimum height=8mm}]
  \node[block] (alice) at (0,0) {Alice\\$U=u\mapsto\rho_u$};
  \node[block] (main) at (4.0,1.35)
    {$\mathcal F$\\correlated Pauli channel};
  \node[block] (helper) at (4.0,-1.35)
    {$\mathcal E_{4,p}$\\two-qubit erasure};
  \node[terminal] (b) at (8.0,2.15) {$B$ (Bob)};
  \node[terminal] (e) at (8.0,0.60) {$E$ (Eve)};
  \node[terminal] (rb) at (8.0,-0.60) {$R_B$ (Bob)};
  \node[terminal] (re) at (8.0,-2.15) {$R_E$ (Eve)};
  \draw[->] (alice.east) to[out=35,in=180]
    node[above,pos=.35] {$A_1A_2$} (main.west);
  \draw[->] (alice.east) to[out=-35,in=180]
    node[below,pos=.40] {$R_1R_2$} (helper.west);
  \draw[->] (main.east) to[out=22,in=180] (b.west);
  \draw[->] (main.east) to[out=-23,in=180] (e.west);
  \draw[->] (helper.east) to[out=23,in=180] (rb.west);
  \draw[->] (helper.east) to[out=-22,in=180] (re.west);
  \node[terminal] (OB) [align=left,anchor=west] at (10.05,1.05)
    {Bob: joint Bell test\\on $BR_B$ if $R_B$ survives};
  \node [terminal,dashed] (OE) [align=left,anchor=west] at (10.05,-1.05)
    {Eve: full complement\\$E_{\mathrm{full}}=ER_E$};
  \draw[->] (b.east) to[out=-22,in=180] (OB.west);
  \draw[->] (rb.east) to[out=-22,in=180] (OB.west);
  \draw[->, dashed] (e.east) to[out=-22,in=180] (OE.west);
  \draw[->, dashed] (re.east) to[out=-22,in=180] (OE.west);
 \end{tikzpicture}
 \caption{Operational configuration for one paired channel use.
 Alice prepares the fully separable state $\rho_u$ on four
 individual qubits.  The two channel inputs are routed to
 $\mathcal F$ and $\mathcal E_{4,p}$.  Bob combines $B$ and
 $R_B$ for a joint Bell-projector test when the helper survives;
 Eve retains both complete complementary outputs $E$ and
 $R_E$.  The arrows specify routing and do not represent
 entanglement in the input preparation.}
 \label{fig:setup}
\end{figure*}
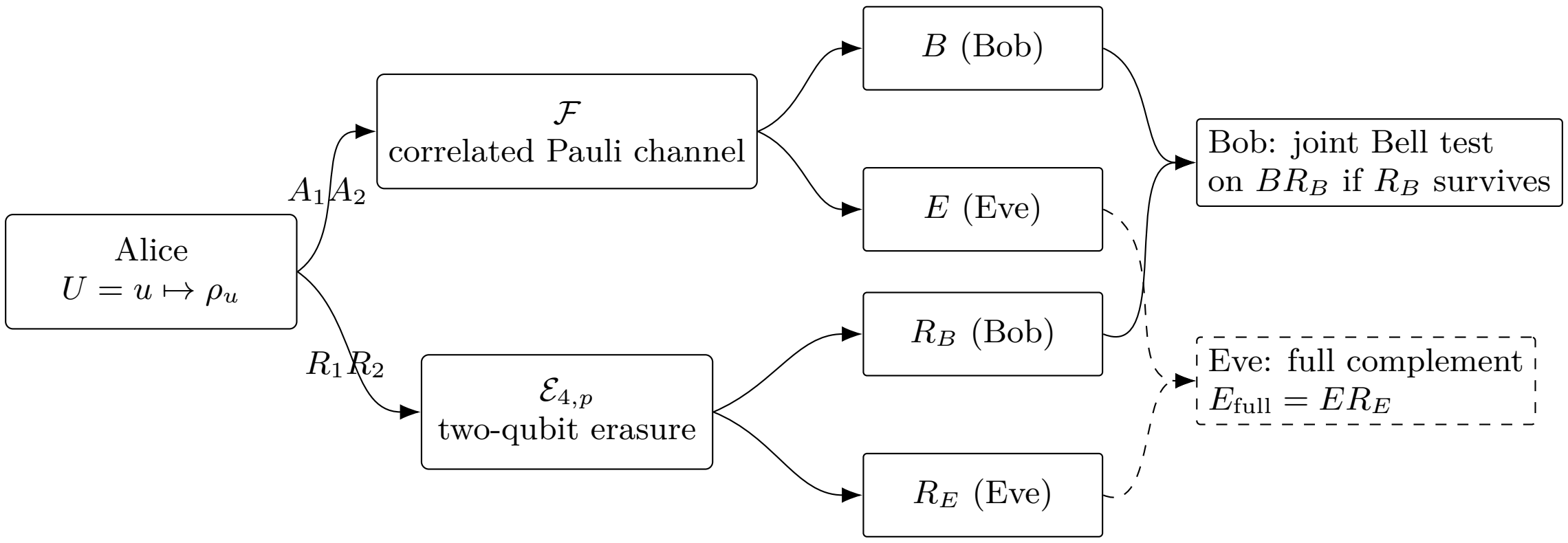

Alice prepares four qubits in two blocks, the main input $A=A_1A_2$ and the helper input $R=R_1R_2$. She draws an equiprobable bit $U$, records its value locally, and sends the two blocks through their respective channels (Fig.~\ref{fig:setup}).

Write $I$ for the qubit identity, $X,Y,Z$ for the Pauli matrices, and $XZ$ for $X\otimes Z$, with the analogous convention for other two-letter words. For $a\in\{X,Y,Z\}$ and $v\in\{+1,-1\}$, write $\pi_a(v)=(I+va)/2$ for a Pauli eigenprojector. A correlated pair can be prepared by a single random sign,
\begin{equation}
C_a^c=\frac{I_4+c\,a\otimes a}{4}
=\frac12\sum_{v=\pm1}\pi_a(v)\otimes\pi_a(cv),\quad c=\pm1.
\label{eq:Ca}
\end{equation}
Using register order $R_1R_2A_1A_2$ and pairing the indicated qubits, define
\begin{align}
\tau_1&=(C_Z^+)_{R_1A_1}\otimes(C_X^+)_{R_2A_2},\nonumber\\
\tau_2&=(C_Y^+)_{R_1A_1}\otimes(C_Y^-)_{R_2A_2},\nonumber\\
\tau_3&=(C_X^-)_{R_1A_1}\otimes(C_Z^-)_{R_2A_2},\nonumber\\
\omega&=(\tau_1+\tau_2+\tau_3)/3,\qquad \mu=I_{16}/16 .
\label{eq:omega}
\end{align}
Table~\ref{tab:prep} gives the twelve pure preparations of $\omega$. Let $\omega_z=(1-z)\omega+z\mu$. The two encoded states are
\begin{equation}
\rho_0=\omega,\qquad \rho_1(t)=\omega_t,\qquad 0\le t\le1 .
\label{eq:code}
\end{equation}
For $U=1$, $t$ is the probability that Alice replaces the background with $\mu=(I_2/2)^{\otimes4}$. Alice prepares $\mu$ by drawing four independent, uniform computational-basis bits. Each letter has the same block marginals $\rho_u^A=\rho_u^R=I_4/4$. Only correlations between $A$ and $R$ encode $U$.

\begin{table}[ht]
\centering
\caption{Preparation of $\omega$. Choose a row and two independent signs $a,b=\pm1$ uniformly. Each of the twelve four-qubit products has weight $1/12$. The subscript specifies the Pauli eigenbasis.}
\label{tab:prep}
\begin{tabular}{ccccc}
\toprule
Row &$R_1$ &$R_2$ &$A_1$ &$A_2$\\
\midrule
1 &$|a\rangle_Z$ &$|b\rangle_X$ &$|a\rangle_Z$ &$|b\rangle_X$\\
2 &$|a\rangle_Y$ &$|-b\rangle_Y$ &$|a\rangle_Y$ &$|b\rangle_Y$\\
3 &$|-a\rangle_X$ &$|-b\rangle_Z$ &$|a\rangle_X$ &$|b\rangle_Z$\\
\bottomrule
\end{tabular}
\end{table}

\subsection{The main channel and the erasure helper}
The main channel $\cF:A_1A_2\to B_1B_2$ applies one of six equiprobable errors~\cite{HalderElkouss2026},
\begin{align}
\mathcal S&=\{XX,YI,IZ,XZ,IY,YZ\},\nonumber\\
\cF(\sigma)&=\tfrac16\sum_{Q\in\mathcal S}Q\sigma Q^\dagger .
\label{eq:F}
\end{align}
In the environment basis $\{|Q\rangle:Q\in\mathcal S\}$, its Stinespring isometry and complementary channel are
\begin{align}
V_{\cF}|\psi\rangle&=\tfrac1{\sqrt6}\sum_{Q\in\mathcal S}(Q|\psi\rangle)_B|Q\rangle_E,\nonumber\\
\cF^c(\sigma)&=\tfrac16\sum_{Q,Q'\in\mathcal S}\Tr(Q'^\dagger Q\sigma)|Q\rangle\langle Q'|.
\label{eq:Fcomp}
\end{align}
The helper is a four-dimensional quantum erasure
channel~\cite{Bennett1997} that takes $R=R_1R_2$ and
erases the two qubits together with probability $p$.
Its two marginals are
\begin{align}
\cE_{4,p}(\sigma)&=(1-p)\sigma\oplus p\Tr(\sigma)\ketbra e,\nonumber\\
\cE^c_{4,p}(\sigma)&=p\sigma\oplus(1-p)\Tr(\sigma)\ketbra e .
\label{eq:E}
\end{align}
Here $|e\rangle$ is orthogonal to the four-dimensional input. Write $R_B,R_E$ for the two flagged helper outputs and $B_{\rm full}=BR_B$, $E_{\rm full}=ER_E$ for Bob's and Eve's complete registers.
\section{Superactivation of private capacity}\label{sec:rate}
\begin{figure*}[t]
\centering\includegraphics[width=.96\textwidth]{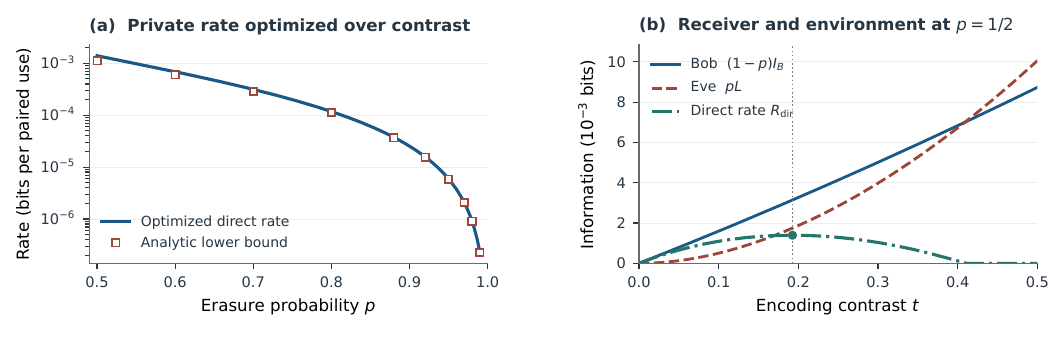}
\caption{(a) The maximum direct rate over $t$ (line) and the analytic lower bound (open squares) as $p$ increases. Their ratio tends to one as $p\to1$. (b) Bob's and Eve's Holevo informations and the positive part of their difference at half erasure. The filled circle marks the maximizing contrast $t_\star\simeq0.192609$.}
\label{fig:rate}
\end{figure*}

\subsection{Zero private capacity of each channel}
A completely positive trace-preserving (CPTP) map $\cD$ satisfies $\cD\circ\cF^c=T_B\circ\cF$, where $T_B$ is matrix transposition in the computational basis~\cite{HalderElkouss2026}. On $n$ main outputs, $\cD^{\otimes n}$ gives their global transpose, which preserves the spectra of every message state and its average. Eve therefore has at least Bob's Holevo information for any main-channel ensemble at any blocklength. For $p\ge1/2$, Eve can simulate Bob's helper by forwarding a received input with conditional probability $(1-p)/p$ and outputting the erasure flag otherwise. Hence the constituent capacities satisfy
\begin{equation}
P(\cF)=P(\cE_{4,p})=0,\qquad 1/2\le p\le1.
\label{eq:zero}
\end{equation}
Appendix~\ref{app:proof} gives the main-channel simulator.

\subsection{Private information of a joint channel use}
For probabilities $v_i$, let $H(v)=-\sum_i v_i\log_2v_i$, with $0\log_2 0=0$. Write $S$ for von Neumann entropy in bits. For a labelled ensemble on $Y$, its Holevo information is $\chi(U:Y)=S(\sum_u p_u\sigma_u^Y)-\sum_u p_u S(\sigma_u^Y)$. When Bob receives $R$, his state is $\beta_z=(\id_R\otimes\cF)(\omega_z)$. Its background spectrum is
\begin{equation}
\spec(\beta_0)=\{0^{\times1},(1/18)^{\times9},(1/12)^{\times6}\},
\label{eq:specB}
\end{equation}
where superscripts denote multiplicities. Each $\beta_z=(1-z)\beta_0+zI_{16}/16$ is diagonal in the product of Bell bases on $R_1B_1$ and $R_2B_2$. Each spectral class is conditionally uniform, so its total probability carries the full information. The three probabilities are
\begin{equation}
\boldsymbol b(z)=\big(z/16,\,1/2+z/16,\,1/2-z/8\big).
\label{eq:b}
\end{equation}
When Eve receives $R$, her state is $\eta_z=(\id_R\otimes\cF^c)(\omega_z)=(1-z)\eta_0+zI_{24}/24$. The four distinct background eigenvalues are
\begin{equation}
\frac{3\pm\sqrt5}{72}\quad(4\text{ each}),\qquad
\frac{3\pm\sqrt2}{72}\quad(8\text{ each}).
\label{eq:specE}
\end{equation}
They are all positive. Appendix~\ref{app:proof} gives spectral certificates. The party receiving only the erasure flag has a message-independent main-channel marginal. With $F_E(z)=S(\eta_z)$, the informative branches therefore give
\begin{align}
I_B(t)&=H(\boldsymbol b(t/2))-\tfrac12 H(\boldsymbol b(0))-\tfrac12H(\boldsymbol b(t)),\nonumber\\
L(t)&=F_E(t/2)-\tfrac12 F_E(0)-\tfrac12 F_E(t).
\label{eq:info}
\end{align}
Bob's two Bell measurements attain $\chi(U:B_{\rm full})=(1-p)I_B(t)$. He can perform them on each surviving use and decode the resulting classical outcomes across the block. Eve's full quantum leakage is $\chi(U:E_{\rm full})=pL(t)$. For this fixed ensemble the quantum wiretap coding theorem~\cite{Devetak2005,Cai2004,Wilde2017} gives the following direct achievable rate
\begin{align}
\Dpriv(p,t)&=(1-p)I_B(t)-pL(t),\nonumber\\
R_{\rm dir}(p,t)&=\max\{0,\Dpriv(p,t)\}
\label{eq:rate}
\end{align}
in bits per use of the channel pair. The bit $U$ labels one use. Equation~\eqref{eq:rate} uses this ensemble directly. The private message is encoded over many uses.

\subsection{A positive private rate with fully separable inputs}
Let $|\Phi_4\rangle=\tfrac12\sum_{j=0}^3|j\rangle_R|j\rangle_B$. This product of two ordinary Bell vectors spans the kernel of $\beta_0$. The choices of axes and signs in Table~\ref{tab:prep} explain the zero. For every product in the table and every error $Q_1\otimes Q_2\in\mathcal S$, at least one of the local overlaps $\langle r_i^*|Q_i|a_i\rangle$ vanishes, where $|r_i\rangle$ and $|a_i\rangle$ are the prepared helper and main qubits. For example, in the first row both overlaps can survive only if $Q_1\in\{I,Z\}$ and $Q_2\in\{I,X\}$, a combination absent from $\mathcal S$. The product of the overlaps, divided by two, is the amplitude for this Bell outcome. For $U=1$ this outcome occurs with probability $t/16$ conditional on survival.

With equal priors, the click occurs with marginal
probability $t/32$. Since a click occurs exclusively
for the letter $U=1$, its occurrence completely
removes Bob's initial uncertainty of one bit.
Even if we neglect the information associated with
the no-click outcome, Bob gains at least $t/32$
bits on average. Moreover, since the click/no-click
measurement is a classical coarse-graining of the
complete Bell measurement, the data-processing
inequality yields
\begin{equation}
I_B(t)\geq I(U:C)\geq\frac{t}{32},
\end{equation}
where $C$ denotes the binary click/no-click outcome.

For Eve, Eq.~\eqref{eq:specE} gives $0\le-F_E''(z)\le17/(28\ln2)$ (Appendix~\ref{app:proof}). The midpoint entropy difference in Eq.~\eqref{eq:info} then gives
\begin{equation}
\Dpriv(p,t)\ge \frac{(1-p)t}{32}-\frac{17p\,t^2}{224\ln2}.
\label{eq:quadratic}
\end{equation}
In particular $I_B(t)=t/32+O(t^2)$ and $L(t)=17t^2/(224\ln2)+O(t^3)$. The zero eigenvalue at Bob and the full-rank background at Eve thus realize the weak-signal mechanism of Refs.~\cite{ZhuWang2026,Hirche2026} with a fully separable encoder.

Let $P_{\rm sep}$ be the supremum of rates $\liminf_n(\log_2 M_n)/n$ for codes with $M_n$ equiprobable messages, vanishing average decoding error, and strong secrecy,
\begin{equation*}
\tfrac12\|\rho_{M E_{\rm full}^n}-\pi_M\otimes\rho_{E_{\rm full}^n}\|_1\longrightarrow0 .
\end{equation*}
Here $\pi_M$ is the uniform message state. At each blocklength, every physical message state must be a convex mixture of products of all $4n$ individual qubits. The encoder uses local private randomness. The communication is unassisted.

\begin{samepage}
\begin{theorem}[Fully separable private encoding]\label{th:activation}
For the channels in Eqs.~\eqref{eq:F} and \eqref{eq:E} and $1/2\le p<1$, both individual private capacities vanish and
\begin{equation}
 P_{\rm sep}(\cF\otimes\cE_{4,p})\ \ge \frac{7\ln2}{2176}\frac{(1-p)^2}{p}>0 .
\label{eq:theorem}
\end{equation}
The unrestricted private capacity of the channel pair is therefore also positive.
\end{theorem}
\end{samepage}
\begin{proof}
Choose $t=(7\ln2/34)(1-p)/p$ in Eq.~\eqref{eq:quadratic}. This lies in $(0,1)$ and gives Eq.~\eqref{eq:theorem}. Standard private coding yields reliable, strongly secret block codes at every smaller positive rate~\cite{Devetak2005,Cai2004}. The state for a message $m$ has the form
\begin{equation}
\sigma_m=\sum_{u^n}r(u^n|m)\,\rho_{u_1}\otimes\cdots\otimes\rho_{u_n},
\label{eq:block}
\end{equation}
where $r(u^n|m)$ is Alice's stochastic encoder. Substituting the local preparations into every factor makes $\sigma_m$ a mixture of $4n$-qubit products. Equation~\eqref{eq:zero} gives the individual zero capacities.
\end{proof}

At $p=1$, Bob receives only the main output and a fixed flag. Dropping the helper at Eve leaves the main-channel complement, which can simulate the transpose of Bob's output at every blocklength. Hence $P(\cF\otimes\cE_{4,1})=0$.

\emph{Where a joint quantum measurement is necessary.}
When the helper arrives, each $\beta_z$ is fully separable across $R_1,R_2,B_1,B_2$, because every Pauli error in $\cF$ acts by single-qubit unitaries. Nevertheless, any decoder that achieves a positive private rate must use a measurement effect with negative partial transpose across the two channel outputs. This follows from Proposition~3 of Ref.~\cite{ZhuWang2026}. To see its application, let $\Gamma=T_{B^n}$ and let $Y_m$ be Bob's full output state for message $m$. Eve's main-channel simulator and helper antidegrader produce $Y_m^\Gamma$. If Bob's effects $M_k$ are all positive under partial transpose (PPT), the operators $M_k^\Gamma$ form a POVM and give Eve exactly his outcome probabilities, $\Tr(M_k^\Gamma Y_m^\Gamma)=\Tr(M_kY_m)$. Reliable private decoding is then impossible. The successful Bell effect $\ketbra{\Phi_4}$ escapes this restriction since its partial transpose is the swap on $R:B$ divided by four.

\begin{table}[t]
\centering
\caption{Private rates for equal priors, in bits per paired use. $R_{\rm dir}^\star$ is the maximum over the contrast $t$ in Eq.~\eqref{eq:code}. The last column is the analytic bound of Theorem~\ref{th:activation}.}
\label{tab:opt}
\begin{tabular}{@{}cccc@{}}
\toprule
$p$&$t_{\rm opt}$&$R_{\rm dir}^\star(p)$&Analytic bound\\
\midrule
$0.50$&$0.192609$&$1.394753\times10^{-3}$&$1.114897\times10^{-3}$\\
$0.65$&$0.089510$&$4.709528\times10^{-4}$&$4.202303\times10^{-4}$\\
$0.80$&$0.038209$&$1.173494\times10^{-4}$&$1.114897\times10^{-4}$\\
$0.95$&$0.007618$&$5.930170\times10^{-6}$&$5.867877\times10^{-6}$\\
\bottomrule
\end{tabular}
\end{table}

At half erasure, the maximum direct rate within Eq.~\eqref{eq:code} is $1.394753\times10^{-3}$ bits per paired use (Table~\ref{tab:opt} and Fig.~\ref{fig:rate}). The signed difference is strictly concave in $t$ throughout the stated erasure regime. Appendix~\ref{app:proof} proves uniqueness of the maximizing contrast for $p<1$ and shows that the analytic bound has the exact leading coefficient of this optimized direct rate as $p\to1$. The earlier entangled Pauli encoding with an active qubit helper attains $3.38974\times10^{-3}$ bits per paired use~\cite{HalderElkouss2026}. Both numbers are achievable rates for specified encodings. Our two-qubit helper permits a local product preparation on every use. These two constructions leave the minimum helper dimension for fully separable activation undetermined.
\section{Encoding discord and the private rate}\label{sec:discord}
\begin{figure*}[t]
\centering\includegraphics[width=.96\textwidth]{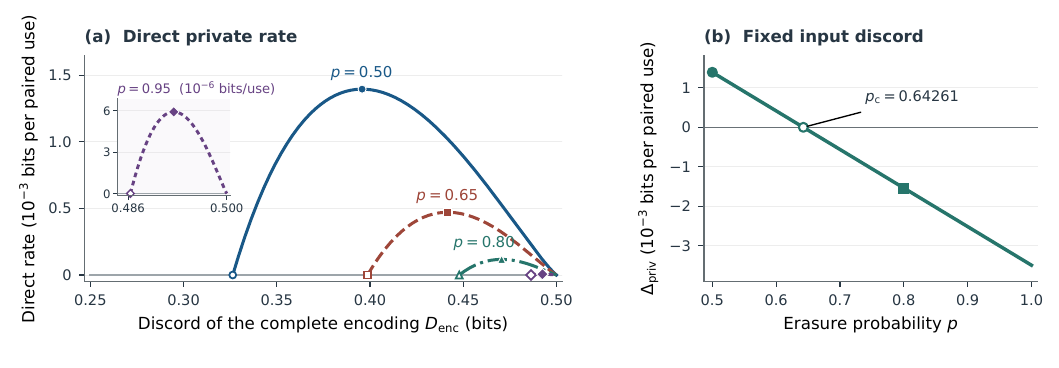}
\caption{(a) Direct rate versus the discord of the complete equal-prior encoding in Eq.~\eqref{eq:Theta}. Each curve varies $t$ at fixed $p$. Open symbols mark the lower threshold for this code in Eq.~\eqref{eq:discordwindow}. Filled symbols give the maximum direct rate. The inset enlarges the $p=0.95$ curve, with rates in $10^{-6}$ bits per paired use. (b) Signed private advantage at the fixed half-erasure optimum $t_\star$. It changes sign at $p=0.64261$ while the input discord stays at $0.39575$ bit.}
\label{fig:discord}
\end{figure*}

\subsection{A bound for one paired channel use}
Both Holevo informations in Eq.~\eqref{eq:rate} concern Alice's choice of the bit $U$. Keeping her classical record of that choice gives the complete encoding
\begin{equation}
\Theta_t=\tfrac12\ketbra0_U\otimes\omega
        +\tfrac12\ketbra1_U\otimes\omega_t .
\label{eq:Theta}
\end{equation}
Alice sends $A$ and $R$ and keeps $U$. Appending this classical register preserves full separability. The helper marginal is $I_4/4$ for either bit, so $I(U:R)=0$. The label identifies which correlations Alice prepared between $A$ and $R$.

Gu \emph{et al.} related discord consumption to the additional information accessible through coherent decoding~\cite{Gu2012}. The comparison here is between the receiver and the full channel environment. For an encoding $\Theta$ with any classical alphabet, we measure $R$ and keep $UA$ as the unmeasured partner. Let $\mathcal M$ be a positive operator-valued measure (POVM) on $R$ and let $J$ be its classical outcome. The one-sided quantum discord, quantifying the minimum
loss of correlations under a local measurement, is
defined as~\cite{OllivierZurek2001,HendersonVedral2001,
KoashiWinter2004,Modi2012}

\begin{equation}
D_{R|UA}(\Theta)
=I(UA:R)_{\Theta}-\sup_{\mathcal M:R\to J} I(UA:J).
\label{eq:discorddef}
\end{equation}
Here $I(C:R)=S(C)+S(R)-S(CR)$. The same measurement acts on the helper for every value of $U$. Discarding $U$ would give the single averaged state $\omega_{t/2}$ and erase the distinction between Alice's two preparations. Keeping $U$ makes Eq.~\eqref{eq:discorddef} a property of the entire encoding. For the following channel class, Eve's Holevo information is at least the information about $U$ that Bob retains after measuring a surviving helper and keeping his main output.

\begin{samepage}
\begin{theorem}[One-use discord bound]\label{th:converse}
Let $\mathcal N:A\to B$ admit a CPTP map $\cD$ with $\cD\mathcal N^c=T_B\mathcal N$ and let the helper be $\cE_{d,p}$ with $1/2\le p\le1$. For every input ensemble $\Theta^{UAR}=\sum_u q_u\ketbra u_U\otimes\rho_u^{AR}$, the private-information difference for one paired use obeys
\begin{equation}
\chi(U:BR_B)-\chi(U:E_{\rm full})\le(1-p)D_{R|UA}(\Theta).
\label{eq:converse}
\end{equation}
\end{theorem}
\end{samepage}
\begin{proof}
Apply the main transpose simulator and the helper antidegrader to Eve's full state. The result is the partial transpose on $B$ of Bob's joint state. Fix a measurement $\mathcal M:R\to J$ on the surviving helper and keep the erasure flag on the other branch. In each classical outcome block, Eve has the transpose of Bob's conditional $B$ state, which has the same spectrum. The statement also holds for the ensemble average. Writing $J_{\rm f}$ for the outcome or flag, data processing gives $\chi(U:E_{\rm full})\ge I(U:BJ_{\rm f})$.

Let $\zeta^{UBR}$ denote the state with $\mathcal N$ applied to $A$ and the helper still present. The flags are independent of $U$, so the loss in Bob's information from this helper measurement is $(1-p)[I(U:BR)-I(U:BJ)]$, with the two quantities evaluated before and after $\mathcal M$ on $\zeta$. By the chain rule,
\begin{align*}
 I(U:BR)-I(U:BJ)
 &= I(UB:R)-I(UB:J)\\
 &\quad-\big[I(B:R)-I(B:J)\big].
\end{align*}
The last bracket is nonnegative. Taking the infimum over helper POVMs bounds the private advantage by $(1-p)D_{R|UB}(\zeta)$. For any fixed helper measurement, dilate it isometrically
to $R\rightarrow JF$. Its information loss on an unmeasured partner $C$ is $I(C:R)-I(C:J)=I(C:F|J),$
which is nonincreasing under local quantum channels
acting on $C$, as follows from strong subadditivity
~\cite{LiebRuskai1973,Wilde2017}.Applying the main channel to the unmeasured partner $UA$ thus yields $D_{R|UB}(\zeta)\leq D_{R|UA}(\Theta)$, consistent with the monotonicity of one-sided discord under local operations on the unmeasured subsystem ~\cite{Streltsov2011}.
\end{proof}
Together, Theorems~\ref{th:activation} and~\ref{th:converse} extend the characterization
of the necessary correlations at the preparation
stage from entanglement to the broader framework
of quantum correlations. In particular, the input
preparations need not exhibit entanglement, but
the complete encoding must possess nonzero quantum
discord to yield a positive one-use private-information
advantage within the considered channel class.
This distinction concerns the resources required
at the encoder and does not eliminate the necessity
of joint quantum measurements at the receiver.
\subsection{Evaluation for the equal-prior encoding}
Write $D_{\rm enc}(t)=D_{R|UA}(\Theta_t)$. The right-hand side of Eq.~\eqref{eq:converse} is nonnegative, so it also bounds the positive part of the private-information difference in Eq.~\eqref{eq:rate},
\begin{equation}
R_{\rm dir}(p,t)\le (1-p)D_{\rm enc}(t).
\label{eq:rateDiscord}
\end{equation}
A positive one-use private advantage therefore requires nonzero discord of the complete encoding.

For $\Theta_t$ the optimal helper measurement jointly measures the commuting observables $K_1=Z\otimes X$ and $K_2=X\otimes Z$ on $R_1R_2$. Appendix~\ref{app:discord} proves that
\begin{equation}
D_{\rm enc}(t)=\frac54+\frac{H(\boldsymbol q(t))-S(\omega_t)}{2}.
\label{eq:exactdiscord}
\end{equation}
Here $\boldsymbol q(z)$ is the spectrum of the conditional state on $A$ for any outcome of this measurement on $\omega_z$,
\begin{equation}
\boldsymbol q(z)=\left(\frac z4,\frac{4-z}{12},
                          \frac{4-z}{12},\frac{4-z}{12}\right).
\label{eq:qspectrum}
\end{equation}
Equation~\eqref{eq:specInput} gives the spectrum of $\omega_t$. The optimal input measurement acts on the helper. Bob's decoder measures the two output pairs $R_1B_1$ and $R_2B_2$.

For this binary encoding, $D_{\rm enc}(t)$ decreases strictly from $1/2$ to $1/4$ bit as $t$ increases from zero to one (Appendix~\ref{app:discord}). Each discord value thus fixes a unique contrast. Figure~\ref{fig:discord}(a) plots the direct rate against that discord at fixed $p$. For $1/2\le p<1$, let $t_0(p)$ be the nonzero root of $\Dpriv(p,t)=0$. Strict concavity in $t$ gives a positive direct rate precisely for
\begin{equation}
D_{\rm enc}(t_0(p))< D_{\rm enc}<1/2 .
\label{eq:discordwindow}
\end{equation}
The lower endpoint for the equal-prior code at half erasure is approximately $0.326383$ bit. At the upper endpoint the two letters coincide. The background correlations then give $1/2$ bit of encoding discord even though the letters convey no information.

Bob's Holevo information gives a tighter upper bound for every curve in Fig.~\ref{fig:discord}(a). On the survival branch, replacing either letter by $\beta_0$ with probability $1-t$ maps $(\beta_0,I_{16}/16)$ to $(\beta_0,\beta_t)$. Data processing and Eq.~\eqref{eq:info} give $I_B(t)\le I_B(1)=0.03903946\ldots$ bit. Since $D_{\rm enc}(t)\ge1/4$ bit and $L(t)\ge0$, for $1/2\le p<1$
\begin{equation*}
 R_{\rm dir}(p,t)\le (1-p)I_B(t)<(1-p)D_{\rm enc}(t).
\end{equation*}
At $p=1$ both upper bounds vanish.

At the half-erasure optimum $t_\star\simeq0.192609$, Bob's and Eve's Holevo informations are $0.00314246$ and $0.00174771$ bit per paired use, respectively. Their difference gives the direct rate $0.00139475$. Here $D_{\rm enc}\simeq0.395751$ bit and the discord bound is $0.197876$ bit per paired use, about $142$ times the achieved rate.

Figure~\ref{fig:discord}(b) holds the input fixed and varies the erasure probability. For $t>0$, Eq.~\eqref{eq:rate} gives the threshold
\begin{equation}
p_{\rm c}(t)=\frac{I_B(t)}{I_B(t)+L(t)} .
\label{eq:pc}
\end{equation}
The signed advantage is positive exactly when $p<p_{\rm c}(t)$. For $t=t_\star$ it crosses zero at $p\simeq0.642608$ and becomes $-0.00153935$ bit at $p=0.80$. The encoding has the same discord at both erasure probabilities. Changing the contrast to $0.038209\ldots$ restores a positive direct rate at $p=0.80$ (Table~\ref{tab:opt}).

A separate distinction concerns the alphabet. At $t=1$ the equal-prior pair $\{\omega,\mu\}$ has $D_{\rm enc}(1)=1/4$ bit and $\Dpriv(1/2,1)=-0.0151901\ldots$ bit. Its direct rate is zero for all $p\ge1/2$. The same two physical preparations can nevertheless carry private information. Given a fresh equiprobable bit $V$, Alice sends $\omega$ for $V=0$. For $V=1$ she sends $\mu$ with probability $s$ and $\omega$ otherwise. The effective letters are $\omega$ and $\omega_s$, so Theorem~\ref{th:activation} applies for an appropriate $s$. The equal priors refer to $V$ in this stochastic encoding. Theorem~\ref{th:converse} bounds the one-use advantage of the specified labelled ensemble. Bounding regularized private capacity would require controlling the encodings at every blocklength.

The significance of Theorem~2 is structural
rather than quantitative. While the
linear-versus-quadratic information mechanism
establishes achievability, the discord bound
provides a complementary necessary condition
on the encoding. In particular, vanishing
encoding discord excludes a positive one-use
private-information advantage, although its
magnitude alone does not determine the
achievable private rate.

\section*{Conclusion}

Our findings extend the characterization of the
necessary quantum correlations in input preparation
beyond entanglement. Specifically, we demonstrate
that entanglement, as a particular form of quantum
correlations, is not necessary for private-capacity
superactivation, whereas nonzero encoding discord
remains necessary for a positive one-use
private-information advantage within the considered
channel class. This result reveals a fundamental
distinction between the quantum resources required
for state preparation and those required for
information extraction, since joint quantum
measurements remain essential at the receiver.

The relationship between encoding discord and the private
rate further demonstrates that the amount of nonclassical
correlations alone does not determine communication
performance. Instead, their operational usefulness depends
on how the encoding and channel dynamics distribute
information between the receiver and the environment.

These observations motivate a broader investigation of
superactivation beyond entanglement-based descriptions.
In particular, determining the minimum quantum resources
required for activation, establishing discord bounds beyond
the one-use regime, and assessing the robustness of separable
encodings under decoherence constitute promising directions
for future research.

\appendix

\counterwithin*{equation}{section}
\renewcommand{\theequation}{\thesection\arabic{equation}}
\renewcommand{\theHequation}{\theHsection.\arabic{equation}}

\section{Channel and rate calculations}\label{app:proof}
For $\cF$, set $W|Q\rangle=(I_4\otimes Q)|\Phi_4\rangle$ for $Q\in\mathcal S$. Pauli orthogonality gives $W^\dagger W=I_6$. The CPTP map $\cD(H)=\Tr_2(WHW^\dagger)$ obeys
\begin{equation}
\cD(|Q\rangle\langle Q'|)=(Q'Q)^T/4 .
\end{equation}
Insertion in Eq.~\eqref{eq:Fcomp} gives $\cD\cF^c=T_B\cF$ on the sixteen input matrix units as in Ref.~\cite{HalderElkouss2026}. The helper antidegrader first reads the erasure flag. It forwards a nonerased input with probability $(1-p)/p$ and declares erasure for every other event.

The sixteen vectors $(I_4\otimes P)|\Phi_4\rangle$, for two-qubit Pauli words $P$, form a product of Bell bases. To check the input spectrum, set $Q^T=s_QQ$, and $P^\dagger QP=e_{PQ}Q$, with signs $s_Q,e_{PQ}=\pm1$. In this basis Eq.~\eqref{eq:pauliexpansion} assigns to $\omega$ the eigenvalue $[1+\sum_Q c_Qs_Q e_{PQ}/3]/16$ for label $P$. Counting and mixing with $I_{16}/16$ gives
\begin{align}
\spec(\omega_z)=\big\{&(z/16)^{\times7},\,[(4-z)/48]^{\times6},\nonumber\\
                      &[(8-5z)/48]^{\times3}\big\}.
\label{eq:specInput}
\end{align}
Each Pauli error permutes the Bell labels, so averaging the eigenvalues over the six shifts in $\mathcal S$ gives Eq.~\eqref{eq:specB}. For the environment let $X_{ij}=\langle i|_R\omega|j\rangle_R$. The entries of $\eta_0$ are $\Tr(Q'^\dagger QX_{ij})/6$ in the basis $(i,Q),(j,Q')$. For $G=72\eta_0-3I_{24}$ the characteristic polynomial is
\begin{equation}
\det(xI-G)=(x^2-5)^4(x^2-2)^8 .
\end{equation}

For the curvature bound, write $\lambda_i$ for the eigenvalues of $\eta_0$ and $d_i=1/24-\lambda_i$. Then
\begin{equation}
-(\ln2)F_E''(z)=\sum_i\frac{d_i^2}{\lambda_i+zd_i}.
\end{equation}
Each term is convex in $z$. The sum takes the values $17/28$ and $1/3$ at $0$ and $1$, so its maximum is $17/28$. Its minimum is $1/3$ because opposite deviations about $1/24$ have equal multiplicity and $1/(u+v)+1/(u-v)\ge2/u$ for $u>|v|$. The midpoint Jensen gap of a function with $0\le-F''\le K$ on $[0,t]$ is at most $Kt^2/8$. Applying this to $F_E$ gives Eq.~\eqref{eq:quadratic}, and Taylor expansion at zero gives its leakage coefficient.

\emph{Uniqueness of the optimal contrast.} For probability vectors $a$ and $a+d$, write $J(t)=H(a+td/2)-[H(a)+H(a+td)]/2$. A zero-background component contributes a linear term. Differentiating the others gives
\begin{equation}
2\ln2\,J''(t)=\sum_{i:a_i>0}
\frac{a_i d_i^2}{(a_i+td_i)(2a_i+td_i)} .
\end{equation}
For Eq.~\eqref{eq:b} the two nonzero-background terms give $2\ln2\, I_B''(t)\le1/256+1/42<1/24$. For Eve take $a_i=\lambda_i$ and $d_i=1/24-\lambda_i$. On the twelve entries above $1/24$, $d_i<0$ and $a_i<1/12$. Each term is at least $d_i^2/(2a_i)>6d_i^2$. On those entries $\sum d_i^2=1/144$, hence $2\ln2\, L''(t)>1/24$. Thus $\Dpriv(p,t)$ is strictly concave for $p\ge1/2$. Its right derivative at zero is $(1-p)/32$. The receiver curvature bound gives $I_B(1)<1/32+1/(96\ln2)$. The lower curvature bound on $-F_E$ gives $L(1)\ge1/(24\ln2)$. Hence $I_B(1)<L(1)$ and $\Dpriv(p,1)<0$. For $1/2\le p<1$, the unique maximizer is the interior zero of its derivative. This gives Table~\ref{tab:opt}. For $r=(1-p)/p\to0$ the stationarity equation reads $L'(t)=rI_B'(t)$. The expansions after Eq.~\eqref{eq:quadratic} give $I_B'(0)=1/32$ and $L''(0)=17/(112\ln2)>0$. The implicit function theorem yields $t_{\rm opt}=(7\ln2/34)r+O(r^2)$. Substituting into Eq.~\eqref{eq:rate} gives
\begin{equation}
\lim_{p\uparrow1}\frac{p\,R_{\rm dir}^\star(p)}{(1-p)^2}
 =\frac{7\ln2}{2176}.
\label{eq:leading}
\end{equation}
The limit refers to the optimized binary encoding.

\emph{Entanglement of the earlier Pauli alphabet.} In Eq.~(25) of Ref.~\cite{HalderElkouss2026}, let $K,L$ be the two main input qubits and $C$ the active helper qubit. Write $|\Phi^\pm\rangle=(|00\rangle\pm|11\rangle)/\sqrt2$ and $|\Psi^\pm\rangle=(|01\rangle\pm|10\rangle)/\sqrt2$ on $LC$. Each value of the flag $K$ has weight $1/2$ in $\sigma_s$. Given $K=0$, the normalized weights on $\Phi^+,\Psi^+$ are $1-s/2,s/2$. Given $K=1$, those on $\Phi^-,\Psi^-$ are $(1+s)/2,(1-s)/2$. The partial transpose of either normalized Bell mixture with weights $w,1-w$ has eigenvalues $1/2,1/2,\pm(w-1/2)$. Restoring the flag weights gives the two block minima $-(1-s)/4$ and $-s/4$, proving
\begin{equation}
\lambda_{\min}(\sigma_s^{T_C})=-\tfrac14\max\{s,1-s\}<0
\qquad(0\le s\le1).
\end{equation}
Tensoring with the fixed helper flag in that construction leaves this negative eigenvalue unchanged.

\section{Optimal helper measurement}\label{app:discord}
Expanding the three preparations in Eq.~\eqref{eq:omega} gives
\begin{equation}
\omega_z=\frac{1}{16}\left[I_{16}+\frac{1-z}{3}
       \sum_{Q\in\mathcal T}c_Q Q_R\otimes Q_A\right].
\label{eq:pauliexpansion}
\end{equation}
The positive-sign words are $ZI,IX,ZX,YI,XZ$ and the negative-sign words are $IY,YY,XI,IZ$. Together these form $\mathcal T$. For an arbitrary nonzero POVM effect $F_j$ on $R$, put $\xi_j=F_j/\Tr F_j$. Since every helper marginal is $I_4/4$, its probability $w_j=\Tr F_j/4$ is independent of the letter. The conditional main-input state is
\begin{equation}
\alpha_j(z)=\frac14\left[I_4+\frac{1-z}{3}
     \sum_{Q\in\mathcal T}c_Q\Tr(\xi_jQ)Q\right].
\label{eq:alphaj}
\end{equation}
Pauli orthogonality gives $\sum_{Q\ne I_4}[\Tr(\xi_jQ)]^2=4\Tr(\xi_j^2)-1\le3$, where the sum runs over the fifteen nonidentity Pauli words. Hence
\begin{equation}
\Tr\alpha_j(z)^2\le P_z:=\frac14+\frac{(1-z)^2}{12} .
\label{eq:purity}
\end{equation}

\emph{Attainment.} Since $K_1K_2=Y\otimes Y$, the four common eigenprojectors $\Pi_{uv}=(I+uK_1)(I+vK_2)/4$, $u,v=\pm1$, have rank one. For outcome $(u,v)$ the sum in Eq.~\eqref{eq:alphaj} becomes $uK_1+vK_2-uvK_1K_2$ on $A$. Its eigenvalues are $-3,1,1,1$. This proves Eq.~\eqref{eq:qspectrum} and saturates Eq.~\eqref{eq:purity} for every outcome.

\emph{Optimality over all POVMs.} The minimum entropy at the relevant purity lies on the four-to-three uniform-distribution boundary of Harremo\"es and Tops\o e~\cite{HarremoesTopsoe2001}. An elementary argument for these states is as follows. Let $0<z<1$, $a=z/4$, $b=(4-z)/12$, and $h(x)=-x\log_2x$. Every eigenvalue $x$ of $\alpha_j(z)$ is at least $a$, since $\alpha_j(z)=(1-z)\alpha_j(0)+z I_4/4$. Choose the quadratic polynomial $g$ satisfying $g(a)=h(a)$, $g(b)=h(b)$ and $g'(b)=h'(b)$. Strict concavity of $h$ makes the quadratic coefficient of $g$ negative. The interpolation remainder has the sign of $h'''(\xi)(x-a)(x-b)^2$ for some $\xi>0$, so $h(x)\ge g(x)$ for $x\ge a$. The four eigenvalues sum to one and their squares sum to at most $P_z=a^2+3b^2$. Therefore
\begin{equation}
S(\alpha_j(z))\ge\sum_i g(x_i)\ge g(a)+3g(b)
                =H(\boldsymbol q(z)).
\end{equation}
Continuity covers $z=0,1$. For $\Theta_t$ the probability $w_j$ is independent of $U$, so both letters retain posterior probability $1/2$ after outcome $j$. The conditional entropy of $UA$ in that block is $1+[S(\alpha_j(0))+S(\alpha_j(t))]/2$. The common eigenbasis attains both entropy minima simultaneously. Denoting its classical outcome by $J$, Eq.~\eqref{eq:discorddef} then gives
\begin{align*}
D_{\rm enc}(t)
 &= S(R)-S(\Theta_t)+S(UA|J)\\
 &= 2+\tfrac12\big[H(\boldsymbol q(0))-S(\omega)\\
 &\hspace{4.4em}{}+H(\boldsymbol q(t))-S(\omega_t)\big].
\end{align*}
Equation~\eqref{eq:specInput} gives $S(\omega)=\log_2 3+3/2$, and Eq.~\eqref{eq:qspectrum} gives $H(\boldsymbol q(0))=\log_2 3$. Substitution proves Eq.~\eqref{eq:exactdiscord}.

Differentiating this expression using Eqs.~\eqref{eq:qspectrum} and~\eqref{eq:specInput} gives, for $0<t<1$,
\begin{equation}
D'_{\rm enc}(t)=\frac{1}{32}\log_2
\frac{(4-t)^2(3t)^3}{(8-5t)^5}<0 .
\end{equation}
Both $4-t$ and $3t$ are strictly smaller than $8-5t$ on this interval. Together with $D_{\rm enc}(0)=1/2$ and $D_{\rm enc}(1)=1/4$, this proves that discord parametrizes the entire contrast interval uniquely.

\bibliographystyle{unsrtnat}
\bibliography{references}

@article{Devetak2005,
  author  = {Devetak, I.},
  title   = {The private classical capacity and quantum
             capacity of a quantum channel},
  journal = {IEEE Trans. Inf. Theory},
  volume  = {51},
  pages   = {44--55},
  year    = {2005},
  doi     = {10.1109/TIT.2004.839515}
}

@article{Cai2004,
  author  = {Cai, N. and Winter, A. and Yeung, R. W.},
  title   = {Quantum privacy and quantum wiretap channels},
  journal = {Probl. Inf. Transm.},
  volume  = {40},
  pages   = {318--336},
  year    = {2004},
  doi     = {10.1007/s11122-005-0002-x}
}

@article{SmithYard2008,
  author  = {Smith, G. and Yard, J.},
  title   = {Quantum communication with zero-capacity channels},
  journal = {Science},
  volume  = {321},
  pages   = {1812--1815},
  year    = {2008},
  doi     = {10.1126/science.1162242}
}

@article{Li2009,
  author  = {Li, K. and Winter, A. and Zou, X. and Guo, G.},
  title   = {Private capacity of quantum channels is not additive},
  journal = {Phys. Rev. Lett.},
  volume  = {103},
  pages   = {120501},
  year    = {2009},
  doi     = {10.1103/PhysRevLett.103.120501}
}

@misc{ZhuWang2026,
  author        = {Zhu, C. and Wang, X.},
  title         = {Private communication via
                   zero-private-capacity quantum channels},
  year          = {2026},
  eprint        = {2609.10520},
  archivePrefix = {arXiv},
  primaryClass  = {quant-ph},
  url           = {https://arxiv.org/abs/2609.10520}
}

@misc{Hirche2026,
  author        = {Hirche, C.},
  title         = {Quantum estimation, channel orders,
                   and private capacity},
  year          = {2026},
  eprint        = {2610.03706},
  archivePrefix = {arXiv},
  primaryClass  = {quant-ph},
  url           = {https://arxiv.org/abs/2610.03706}
}

@article{Gu2012,
  author  = {Gu, M. and Chrzanowski, H. M. and Assad, S. M.
             and Symul, T. and Modi, K. and Ralph, T. C.
             and Vedral, V. and Lam, P. K.},
  title   = {Observing the operational significance
             of discord consumption},
  journal = {Nat. Phys.},
  volume  = {8},
  pages   = {671--675},
  year    = {2012},
  doi     = {10.1038/nphys2376}
}

@article{OllivierZurek2001,
  author  = {Ollivier, H. and Zurek, W. H.},
  title   = {Quantum discord: A measure of the
             quantumness of correlations},
  journal = {Phys. Rev. Lett.},
  volume  = {88},
  pages   = {017901},
  year    = {2001},
  doi     = {10.1103/PhysRevLett.88.017901}
}

@article{KoashiWinter2004,
  author  = {Koashi, M. and Winter, A.},
  title   = {Monogamy of quantum entanglement
             and other correlations},
  journal = {Phys. Rev. A},
  volume  = {69},
  pages   = {022309},
  year    = {2004},
  doi     = {10.1103/PhysRevA.69.022309}
}

@article{HarremoesTopsoe2001,
  author  = {Harremo{\"e}s, P. and Tops{\o}e, F.},
  title   = {Inequalities between entropy and index
             of coincidence derived from information diagrams},
  journal = {IEEE Trans. Inf. Theory},
  volume  = {47},
  pages   = {2944--2960},
  year    = {2001},
  doi     = {10.1109/18.959272}
}

@article{YuEberly2009,
  author  = {Yu, T. and Eberly, J. H.},
  title   = {Sudden death of entanglement},
  journal = {Science},
  volume  = {323},
  pages   = {598--601},
  year    = {2009},
  doi     = {10.1126/science.1167343}
}

@article{Modi2012,
  author  = {Modi, K. and Brodutch, A. and Cable, H.
             and Paterek, T. and Vedral, V.},
  title   = {The classical-quantum boundary for correlations:
             Discord and related measures},
  journal = {Rev. Mod. Phys.},
  volume  = {84},
  pages   = {1655--1707},
  year    = {2012},
  doi     = {10.1103/RevModPhys.84.1655}
}

@article{Werlang2009,
  author  = {Werlang, T. and Souza, S. and Fanchini, F. F.
             and Villas Boas, C. J.},
  title   = {Robustness of quantum discord to sudden death},
  journal = {Phys. Rev. A},
  volume  = {80},
  pages   = {024103},
  year    = {2009},
  doi     = {10.1103/PhysRevA.80.024103}
}

@article{Mazzola2010,
  author  = {Mazzola, L. and Piilo, J. and Maniscalco, S.},
  title   = {Sudden transition between classical
             and quantum decoherence},
  journal = {Phys. Rev. Lett.},
  volume  = {104},
  pages   = {200401},
  year    = {2010},
  doi     = {10.1103/PhysRevLett.104.200401}
}

@misc{HalderElkouss2026,
      title={Private communication from Pauli channels with no privacy}, 
      author={Uthirakalyani G and Pritam Halder and David Elkouss},
      year={2026},
      eprint={2609.20133},
      archivePrefix={arXiv},
      primaryClass={quant-ph},
      url={https://arxiv.org/abs/2609.20133}, 
}

@article{SmithSmolin2009Privacy,
  author  = {Smith, G. and Smolin, J. A.},
  title   = {Extensive Nonadditivity of Privacy},
  journal = {Phys. Rev. Lett.},
  volume  = {103},
  pages   = {120503},
  year    = {2009},
  doi     = {10.1103/PhysRevLett.103.120503}
}

@article{SmithSmolinYard2011,
  author  = {Smith, G. and Smolin, J. A. and Yard, J.},
  title   = {Quantum communication with Gaussian
             channels of zero quantum capacity},
  journal = {Nat. Photonics},
  volume  = {5},
  pages   = {624--627},
  year    = {2011},
  doi     = {10.1038/nphoton.2011.203}
}

@article{Cavalcanti2011,
  author  = {Cavalcanti, D. and Aolita, L.
             and Boixo, S. and Modi, K.
             and Piani, M. and Winter, A.},
  title   = {Operational interpretations of quantum discord},
  journal = {Phys. Rev. A},
  volume  = {83},
  pages   = {032324},
  year    = {2011},
  doi     = {10.1103/PhysRevA.83.032324}
}

@article{MadhokDatta2011,
  author  = {Madhok, V. and Datta, A.},
  title   = {Interpreting quantum discord through
             quantum state merging},
  journal = {Phys. Rev. A},
  volume  = {83},
  pages   = {032323},
  year    = {2011},
  doi     = {10.1103/PhysRevA.83.032323}
}

@article{Auccaise2011,
  author  = {Auccaise, R. and C{\'e}leri, L. C.
             and Soares-Pinto, D. O. and deAzevedo, E. R.
             and Maziero, J. and Souza, A. M.
             and Bonagamba, T. J. and Sarthour, R. S.
             and Oliveira, I. S. and Serra, R. M.},
  title   = {Environment-Induced Sudden Transition
             in Quantum Discord Dynamics},
  journal = {Phys. Rev. Lett.},
  volume  = {107},
  pages   = {140403},
  year    = {2011},
  doi     = {10.1103/PhysRevLett.107.140403}
}

@book{Wilde2017,
  author    = {Wilde, M. M.},
  title     = {Quantum Information Theory},
  edition   = {2},
  publisher = {Cambridge University Press},
  year      = {2017}
}

@article{Bennett1997,
  author  = {Bennett, C. H. and DiVincenzo, D. P.
             and Smolin, J. A.},
  title   = {Capacities of Quantum Erasure Channels},
  journal = {Phys. Rev. Lett.},
  volume  = {78},
  pages   = {3217--3220},
  year    = {1997},
  doi     = {10.1103/PhysRevLett.78.3217}
}

@article{HendersonVedral2001,
  author  = {Henderson, L. and Vedral, V.},
  title   = {Classical, quantum and total correlations},
  journal = {J. Phys. A: Math. Gen.},
  volume  = {34},
  pages   = {6899--6905},
  year    = {2001},
  doi     = {10.1088/0305-4470/34/35/315}
}

@article{LiebRuskai1973,
  author  = {Lieb, E. H. and Ruskai, M. B.},
  title   = {A Fundamental Property of
             Quantum-Mechanical Entropy},
  journal = {Phys. Rev. Lett.},
  volume  = {30},
  pages   = {434--436},
  year    = {1973},
  doi     = {10.1103/PhysRevLett.30.434}
}

@article{Streltsov2011,
  author  = {Streltsov, A. and Kampermann, H.
             and Bru{\ss}, D.},
  title   = {Behavior of Quantum Correlations
             under Local Noise},
  journal = {Phys. Rev. Lett.},
  volume  = {107},
  pages   = {170502},
  year    = {2011},
  doi     = {10.1103/PhysRevLett.107.170502}
}

@article{Piani2008,
  author  = {Piani, M. and Horodecki, P.
             and Horodecki, R.},
  title   = {No-Local-Broadcasting Theorem
             for Multipartite Quantum Correlations},
  journal = {Phys. Rev. Lett.},
  volume  = {100},
  pages   = {090502},
  year    = {2008},
  doi     = {10.1103/PhysRevLett.100.090502}
}

\end{document}